\documentclass[11pt, reprint,showkeys, amsmath,amssymb, aps, nofootinbib, floatfix]{revtex4-2}
\DeclareUnicodeCharacter{2212}{\textendash}
\usepackage{graphicx,subfigure}
\graphicspath{{figures/}}
\usepackage[export]{adjustbox}
\usepackage{dcolumn}
\usepackage{tabularx}
\usepackage{bm}
\usepackage{xcolor}
\usepackage{slashed,cancel}
\usepackage{multirow}
\usepackage{float}
\usepackage{capt-of}
\usepackage{comment}
\usepackage{mathrsfs}
\usepackage{enumitem}
\usepackage{booktabs}
\usepackage[colorlinks=true,linkcolor=blue,urlcolor=blue,citecolor=blue]{hyperref}

\allowdisplaybreaks

\begin{document}
\preprint{APS/123-QED}

\title{Quantum Estimation of NSI Parameters in Three-Flavor Neutrino Oscillations}

\author{Bhavna Yadav}
\email{bhavnayadav04@ustc.edu.cn} %
	
\author{Yu Shi }
\email{yu\_shi@ustc.edu.cn} %
\affiliation{Wilczek Quantum Center, Shanghai Institute for Advanced Studies, University of Science and Technology of China, Shanghai 201315, China}
\affiliation{University of Science and Technology of China, Hefei 230026, China }

\begin{abstract}
In this work we use quantum estimation theory to quantify the sensitivity of three-flavor neutrino states to variations in the standard CP-violating phase ($\delta_{\rm CP}$), and the NSI parameters. We study neutrino oscillations with the NSI couplings  $\epsilon_{e\mu}$ and $\epsilon_{e\tau}$ separately, and construct the corresponding QFIMs to investigate the sensitivity to $\delta_{\rm CP}$, the NSI magnitude, and the NSI phase, using the parameter sets $(\delta_{\rm CP},|\epsilon_{e\mu}|,\phi_{e\mu})$ and $(\delta_{\rm CP},|\epsilon_{e\tau}|,\phi_{e\tau})$, respectively. We study how the sensitivity to each parameter varies  with neutrino energy and how different parameters are coupled to each other. We also compare the QFIM with the classical Fisher information matrix (CFIM) obtained from flavor measurements for a DUNE-like baseline. In both NSI scenarios, the QFI for $\delta_{\rm CP}$ reaches its maximum around $2-3\,\mathrm{GeV}$, where it shows a small increase compared with the standard oscillation case including matter effects. In the $\epsilon_{e\mu}$ scenario, both  $|\epsilon_{e\mu}|$ and   $\phi_{e\mu}$ show increasing QFI values with energy. In contrast, in the $\epsilon_{e\tau}$ scenario, the QFI values for both $|\epsilon_{e\tau}|$ and $\phi_{e\tau}$ are higher around $2\,\mathrm{GeV}$ and decrease at higher energies. The comparison between QFIM and CFIM   reveals a substantial difference in the information available for $\delta_{\rm CP}$, while closer agreement emerges for $\phi_{e\tau}$ around $2$-$3\,\mathrm{GeV}$ and for $\phi_{e\mu}$ around $5$-$8\,\mathrm{GeV}$. We also calculate the quantum Cramér–Rao bounds to examine the attainable precision benchmarks for individual parameter estimation and the formal precision limits for simultaneous estimation of all three parameters. The full-matrix estimation bounds can substantially exceed the corresponding diagonal bounds, demonstrating that high individual parameter sensitivity does not necessarily imply high precision in multiparameter estimation. These multiparameter bounds represent formal local benchmarks and are not necessarily jointly attainable.

\end{abstract}

\maketitle

\section{Introduction}

Neutrino oscillations provide compelling evidence for physics beyond the minimal Standard Model (SM), establishing that neutrinos have nonzero masses and undergo flavor mixing~\cite{Super-Kamiokande:1998kpq, SNO:2002tuh, KamLAND:2004mhv, Super-Kamiokande:2016yck}. The three-flavor framework, described by the Pontecorvo–Maki–Nakagawa–Sakata (PMNS) matrix~\cite{PMNS, Maki:1962mu}, provides the standard description of flavor conversion and accommodates charge-parity (CP) violation in the lepton sector through the Dirac CP-violating phase, \(\delta_{\rm CP}\). Despite significant progress in determining the neutrino mixing parameters, the precise determination of \(\delta_{\rm CP}\), the neutrino mass ordering, and the possibility of physics beyond the standard three-flavor oscillation framework remain important open questions~\cite{Capozzi:2021fjo, Esteban:2024eli, Agarwalla:2016fkh, Rahaman:2022rfp, DiLodovico:2023jgr, T2K:2025wet}. Current and forthcoming long-baseline accelerator experiments, including T2K~\cite{Abe2023T2K}, NO\(\nu\)A~\cite{Acero2022NOvA}, and the Deep Underground Neutrino Experiment (DUNE)~\cite{Abi2020DUNE}, offer important opportunities to investigate these questions and improve our understanding of neutrino oscillations.

NSI provide a possible framework for investigating physics beyond the SM and can modify neutrino production, detection, and propagation~\cite{Ohlsson:2012kf,Farzan:2017xuy,Miranda:2015lea,Dev:2019}. In particular, vector NSI introduces additional effective matter potentials through coherent forward scattering, modifying the neutrino propagation Hamiltonian and consequently the flavor-transition probabilities. In recent long-baseline accelerator experiments, T2K and NO\(\nu\)A have reported different preferred values of the \(\delta_{\rm CP}\), with the discrepancy motivating investigations of possible new physics contributions to neutrino propagation~\cite{ChatterjeePalazzo2021, Denton:2021, Rahaman:2022rfp, ChatterjeePalazzo2024, Esteban:2024eli}. Among the proposed possibilities, flavor-changing NSI have received considerable attention because their additional complex phases can introduce new sources of CP-phase dependence into neutrino oscillations. In particular, the \(\epsilon_{e\mu}\) and \(\epsilon_{e\tau}\) interactions are of special interest because they can affect the \(\nu_\mu\rightarrow\nu_e\) appearance channel, which is central to long-baseline accelerator experiments. Their magnitudes and complex phases can influence the oscillation probabilities and their dependence on \(\delta_{\rm CP}\), making these interactions interesting candidates for investigating neutrino oscillations beyond the SM framework.

The study of neutrino oscillations primarily relies on transition probabilities and statistical comparisons between theoretical predictions and experimentally observed event distributions. A complementary perspective can be obtained through quantum estimation theory, which provides a framework for characterizing the information encoded in a quantum state about the physical parameters governing its evolution~\cite{Jaynes:1957zza, Helstrom:1969fri, Lu:2010ktl, Toth:2014msl, Abi2020DUNE}. The quantum Fisher information (QFI) quantifies the local sensitivity of a quantum state to variations in an unknown parameter~\cite{Fisher:1925mvw, Liu:2015unitary} and establishes a quantum Cramér–Rao bound on its estimation precision~\cite{Cramer1946, Rao1992}. When multiple parameters are simultaneously unknown, the quantum Fisher information matrix (QFIM) provides a multiparameter description of the information content of the state~\cite{BraunsteinCaves1994, Paris:2008zgg, Liu:2020, Albarelli:2020}. Its diagonal elements characterize the individual parameter sensitivities, while its off-diagonal elements describe the coupling between different parameter variations in the information matrix. Applying this formalism to neutrino oscillations offers an opportunity to investigate the information encoded in the propagated neutrino state about the magnitudes and phases of NSI couplings. The QFIM allows us to examine the individual sensitivities to these non-standard parameters and their interplay with the standard CP-violating phase \(\delta_{\rm CP}\), thereby providing a complementary perspective on the multiparameter estimation of NSI effects.

While the QFIM characterizes the information encoded in the quantum state, the information accessible through an actual measurement depends on the choice of measurement observable. In neutrino oscillation experiments, flavor detection provides a natural measurement scheme, in which the measurement outcomes correspond to the different neutrino flavors. The classical Fisher information matrix (CFIM), constructed from the flavor-transition probabilities, quantifies the information about the unknown parameters accessible through this measurement~\cite{Rao1992, VanTrees1968}. Comparing the QFIM and CFIM therefore provides insight into how effectively flavor measurements access the quantum information encoded in the propagated neutrino state. Furthermore, examining the normalized off-diagonal elements of these matrices allows us to characterize the relative coupling between different parameter variations within the quantum and classical information descriptions. The inverse of the QFIM also provides multiparameter estimation bounds that account for the influence of other unknown parameters, complementing the individual parameter bounds obtained from its diagonal elements~\cite{Ragy:2016,Liu:2020}. Such a comparison offers a broader perspective on the information available for estimating NSI parameters through neutrino oscillations.

Quantum estimation theory has increasingly been explored in neutrino physics as a complementary approach to investigating the information content of neutrino states and the sensitivity of oscillation observables to fundamental parameters. Early studies investigated the application of QFI to parameter estimation in two-flavor neutrino oscillations~\cite{Nogueira:2016qsk}, while subsequent works extended this framework to three-flavor oscillations and multiparameter estimation, examining parameter sensitivities, information coupling, and quantum Cramér–Rao bounds~\cite{Ignoti:2025rxr, Yadav:2026lsx, Frugiuele:2026yeq, Farooq:2026eap, Chundawat:2026jjd, Chundawat:2026lcm}. More recent investigations have focused on the accessibility of quantum information through flavor measurements, comparisons between quantum and classical Fisher information, and the operational aspects of multiparameter estimation, including parameter identifiability and the attainability of precision bounds in long-baseline experiments~\cite{Huang2026,Yadav2026Multiparameter, Lu2026, Shu2026JUNO}. In parallel, quantum-information resources have been studied in neutrino oscillations under different propagation and decoherence scenarios~\cite{Loulijat2026,Dixit2026}. Despite these developments, a systematic investigation of the information encoded in three-flavor neutrino states about the magnitudes and complex phases of vector NSI couplings, together with their interplay with the standard CP-violating phase, remains an important direction to explore. Examining the quantum and classical Fisher information associated with these parameters, their normalized information coupling, and the corresponding multiparameter estimation bounds can extend existing quantum-estimation studies to the investigation of vector NSI in neutrino oscillations.  In this work, we extend the quantum Fisher information analysis of neutrino oscillations to the estimation of complex vector NSI parameters. We separately investigate the flavor-changing channels \(\epsilon_{e\mu}\) and \(\epsilon_{e\tau}\), considering both their magnitudes and phases along with the standard CP-violating phase. In addition to studying individual parameter sensitivities, we examine normalized information-coupling coefficients, compare quantum and classical Fisher information, and investigate the corresponding multiparameter estimation bounds. This provides a comparative study of quantum information and its accessibility through ideal flavor measurements in the two NSI scenarios.

The paper is organized as follows. Section \ref{2} presents the theoretical framework for three-flavor neutrino propagation in matter, including the standard Hamiltonian and vector NSI contributions. Section \ref{3} introduces the quantum and classical Fisher information formalisms, together with the normalized information-coupling coefficients and multiparameter estimation bounds. Section \ref{4} presents and discusses the numerical results for the \(\epsilon_{e\mu}\) and \(\epsilon_{e\tau}\) scenarios. Finally, Section \ref{5} summarizes the main findings and discusses possible directions for future investigations.

\section{Formalism: Neutrino Oscillations in Matter with NSI}\label{2}

Neutrino flavor oscillations originate from the mismatch between the flavor and mass eigenstates. In the three-flavor framework, the flavor eigenstates \(|\nu_\alpha\rangle\), with \(\alpha=e,\mu,\tau\), are related to the mass eigenstates \(|\nu_i\rangle\), with \(i=1,2,3\), through the Pontecorvo–Maki–Nakagawa–Sakata (PMNS) mixing matrix \(U\)~\cite{PMNS, Maki:1962mu}:
\begin{equation}
|\nu_\alpha\rangle=\sum_{i=1}^{3}U_{\alpha i}^{*}|\nu_i\rangle.
\end{equation}
The PMNS matrix, $U_{\rm PMNS}$, is parametrized in terms of three mixing angles, \(\theta_{12}\), \(\theta_{13}\), and \(\theta_{23}\), and the Dirac CP-violating phase \(\delta_{\rm CP}\), which is parametrized as
\begin{equation}
\begin{pmatrix}
c_{12}c_{13} & s_{12}c_{13} & s_{13}e^{-i\delta_{\rm CP}}\\
-s_{12}c_{23}-c_{12}s_{23}s_{13}e^{i\delta_{\rm CP}}
& c_{12}c_{23}-s_{12}s_{23}s_{13}e^{i\delta_{\rm CP}}
& s_{23}c_{13}\\
s_{12}s_{23}-c_{12}c_{23}s_{13}e^{i\delta_{\rm CP}}
&-c_{12}s_{23}-s_{12}c_{23}s_{13}e^{i\delta_{\rm CP}}
&c_{23}c_{13}
\end{pmatrix},
\end{equation}
where $s_{ij}=\sin\theta_{ij}$ and
$c_{ij}=\cos\theta_{ij}$.
We neglect Majorana phases, as they do not affect
neutrino oscillation probabilities.
For relativistic neutrinos, their propagation in the flavor basis is described by the Schrödinger-like evolution equation~\cite{Giunti:2007ry, Ohlsson:1999xb}
\begin{equation}
i\frac{d}{dx}|\nu(x)\rangle=H|\nu(x)\rangle,
\end{equation}
where \(H\) is the effective Hamiltonian.

In the presence of ordinary matter and vector NSI, the effective Hamiltonian can be expressed as
\begin{equation}
H=H_{\rm vac}+H_{\rm mat}+H_{\rm NSI}.
\end{equation}
The vacuum contribution is given by
\begin{equation}
H_{\rm vac}=\frac{1}{2E}UM^2U^\dagger,
\end{equation}
where \(E\) is the neutrino energy and
\begin{equation}
M^2=\operatorname{diag}(m_1^2,m_2^2,m_3^2).
\end{equation}
Since an overall multiple of the identity contributes only an unobservable global phase to the evolved state, the mass-squared matrix can be expressed in terms of the mass-squared differences as
\begin{equation}
H_{\rm vac}=\frac{1}{2E}U
\begin{pmatrix}
0&0&0\\
0&\Delta m_{21}^2&0\\
0&0&\Delta m_{31}^2
\end{pmatrix}
U^\dagger,
\end{equation}
where \(\Delta m_{ij}^2=m_i^2-m_j^2\).

During propagation through ordinary matter, coherent forward scattering of electron neutrinos with electrons generates the standard charged-current matter potential. After omitting the flavor-universal neutral-current contribution, the matter Hamiltonian takes the form
\begin{equation}
H_{\rm mat}=V_{\rm CC}
\begin{pmatrix}
1&0&0\\
0&0&0\\
0&0&0
\end{pmatrix},
\qquad
V_{\rm CC}=\sqrt{2}G_FN_e,
\end{equation}
where \(G_F\) is the Fermi coupling constant and \(N_e\) denotes the electron number density. We consider a constant matter density of $\rho = 2.84\,\mathrm{g\,cm^{-3}}$, corresponding to a charged-current matter potential of $V_{\rm CC} = 1.08 \times 10^{-13}\,\mathrm{eV}$~\cite{Denton:2021}.

Vector NSI introduce additional effective matter potentials through non-standard coherent forward-scattering interactions of neutrinos with matter fermions. Their contribution to the propagation Hamiltonian is parametrized as
\begin{equation}
H_{\rm NSI}=V_{\rm CC}\epsilon,
\end{equation}
where \(\epsilon\) is a dimensionless Hermitian matrix of effective NSI couplings in matter. In the general case, these effective couplings can be expressed in terms of the interactions with electrons, up quarks and down quarks as
\begin{equation}
\epsilon_{\alpha\beta}
=\sum_{f=e,u,d}Y_f\epsilon_{\alpha\beta}^{f},
\end{equation}
where \(Y_f=N_f/N_e\) denotes the number density of the fermion \(f\) relative to the electron number density, and \(\epsilon_{\alpha\beta}^{f}\) represents the corresponding NSI coupling. The effective NSI matrix is written as
\begin{equation}
\epsilon=
\begin{pmatrix}
\epsilon_{ee}&\epsilon_{e\mu}&\epsilon_{e\tau}\\
\epsilon_{e\mu}^{*}&\epsilon_{\mu\mu}&\epsilon_{\mu\tau}\\
\epsilon_{e\tau}^{*}&\epsilon_{\mu\tau}^{*}&\epsilon_{\tau\tau}
\end{pmatrix}.
\end{equation}
The diagonal elements are real, whereas the off-diagonal elements can be complex and introduce additional phases into neutrino propagation~\cite{Coloma:2023, Kopp:2007ne, NuFIT2026}.

In this work, we focus on the flavor-changing NSI couplings \(\epsilon_{e\mu}\) and \(\epsilon_{e\tau}\), which are considered independently~\cite{Denton:2021}. Each complex coupling is parametrized as
\begin{equation}
\epsilon_{\alpha\beta}
=|\epsilon_{\alpha\beta}|e^{i\phi_{\alpha\beta}},
\qquad \alpha\beta=e\mu,e\tau,
\end{equation}
where \(|\epsilon_{\alpha\beta}|\) and \(\phi_{\alpha\beta}\) denote its magnitude and phase, respectively, with $\epsilon_{\beta\alpha}=\epsilon_{\alpha\beta}^{*}$, ensuring that the NSI matrix is Hermitian. Accordingly, two separate NSI scenarios are considered. In the first scenario, only \(\epsilon_{e\mu}\) and its Hermitian conjugate are retained:
\begin{equation}
\epsilon^{(e\mu)}=
\begin{pmatrix}
0&\epsilon_{e\mu}&0\\
\epsilon_{e\mu}^{*}&0&0\\
0&0&0
\end{pmatrix}.
\end{equation}
In the second scenario, only \(\epsilon_{e\tau}\) and its Hermitian conjugate are retained:
\begin{equation}
\epsilon^{(e\tau)}=
\begin{pmatrix}
0&0&\epsilon_{e\tau}\\
0&0&0\\
\epsilon_{e\tau}^{*}&0&0
\end{pmatrix}.
\end{equation}
All other NSI parameters are set to zero in each scenario. Consequently, the parameter space investigated in each case is characterized by \((\delta_{\rm CP},|\epsilon_{\alpha\beta}|,\phi_{\alpha\beta})\).

For constant matter density, the Hamiltonian is independent of the propagation coordinate, and the evolution operator over a baseline \(L\) is given by
\begin{equation}
S(L)=e^{-iHL}.
\end{equation}
Considering an initially produced muon neutrino, the propagated state is
\begin{equation}
|\nu(L)\rangle=S(L)|\nu_\mu\rangle.
\end{equation}
The transition amplitude from the initial muon-neutrino state to a final flavor \(\beta\) is~\cite{Ohlsson:1999xb}
\begin{equation}
\mathcal A_{\mu\rightarrow\beta}(L)
=\langle\nu_\beta|S(L)|\nu_\mu\rangle,
\end{equation}
and the corresponding flavor-transition probability is
\begin{equation}
P_{\mu\rightarrow\beta}(L)
=\left|\mathcal A_{\mu\rightarrow\beta}(L)\right|^2,
\qquad \beta=e,\mu,\tau.
\end{equation}
The dependence of the propagated state and its flavor-transition probabilities on the standard oscillation parameters and the complex NSI coupling provides the foundation for investigating the quantum and classical information associated with the parameters of interest.

\section{ Quantum and Classical Fisher Information}\label{3}

To investigate the information encoded in the propagated neutrino state about the parameters of interest, we employ quantum estimation theory. Considering an initially prepared muon-flavor neutrino,
\begin{equation}
|\nu_\mu(0)\rangle=
\begin{pmatrix}
0\\1\\0
\end{pmatrix},
\end{equation}
the evolved state after propagation over a baseline \(L\) with energy \(E\) is given by
\begin{equation}
|\psi(\boldsymbol{\lambda};L,E)\rangle
=S(L,E;\boldsymbol{\lambda})|\nu_\mu(0)\rangle,
\end{equation}
where \(S\) is the evolution operator and \(\boldsymbol{\lambda}\) denotes the vector of parameters to be estimated. For the two NSI scenarios considered in this work, the parameter vectors are defined as
\begin{equation}
\boldsymbol{\lambda}_{e\mu}
=\left(\delta_{\rm CP},|\epsilon_{e\mu}|,\phi_{e\mu}\right),
\qquad
\boldsymbol{\lambda}_{e\tau}
=\left(\delta_{\rm CP},|\epsilon_{e\tau}|,\phi_{e\tau}\right).
\end{equation}
The remaining oscillation parameters and matter density are treated as fixed quantities in the present analysis.

For a normalized pure quantum state \(|\psi(\boldsymbol{\lambda})\rangle\), the QFIM is defined as~~\cite{BraunsteinCaves1994,Paris:2008zgg,Liu:2020}
\begin{equation}
F_{ij}^{Q}
=4\,{\rm Re}\left[
\langle\partial_i\psi|\partial_j\psi\rangle
-\langle\partial_i\psi|\psi\rangle
\langle\psi|\partial_j\psi\rangle
\right],
\end{equation}
where \(\partial_i\equiv\partial/\partial\lambda_i\). The QFIM is a real, symmetric and positive-semidefinite matrix that characterizes the local sensitivity of the quantum state to variations in the parameters. Its diagonal elements quantify the quantum Fisher information associated with individual parameters, whereas its off-diagonal elements describe the coupling between different parameter variations within the information matrix.

For the \(\epsilon_{e\mu}\) scenario, the QFIM can be expressed as
\begin{equation}
F_Q^{e\mu}=
\begin{pmatrix}
F_{\delta\delta}&F_{\delta|\epsilon|}&F_{\delta\phi}\\
F_{\delta|\epsilon|}&F_{|\epsilon|\|\epsilon|}&F_{|\epsilon|\phi}\\
F_{\delta\phi}&F_{|\epsilon|\phi}&F_{\phi\phi}
\end{pmatrix},
\end{equation}
where \(|\epsilon|\equiv|\epsilon_{e\mu}|\), \(\phi\equiv\phi_{e\mu}\), and the subscripts denote derivatives with respect to the corresponding parameters. An analogous matrix is constructed for the \(\epsilon_{e\tau}\) scenario, with \(|\epsilon|\equiv|\epsilon_{e\tau}|\) and \(\phi\equiv\phi_{e\tau}\). Thus, each scenario is described by six independent QFIM elements, comprising three diagonal and three off-diagonal elements. Their energy dependence provides information about the individual parameter sensitivities and the coupling between \(\delta_{\rm CP}\), the NSI magnitude, and the NSI phase.

The quantum Cramér–Rao bound (QCRB) establishes a lower bound on the covariance of an unbiased parameter estimator in terms of the QFIM. For an individual parameter, the corresponding variance bound is~\cite{Cramer1946, Rao1992}
\begin{equation}
{\rm Var}(\hat{\lambda}_i)
\geq \frac{1}{N F_{ii}^{Q}},
\end{equation}
where \(N\) is the number of independent and identically prepared probes. For simultaneous estimation of multiple parameters, the matrix form of the bound is
\begin{equation}
\operatorname{Cov}(\hat{\boldsymbol{\lambda}})
\succeq \frac{1}{N}(F_Q)^{-1},
\end{equation}
provided that the QFIM is invertible. The diagonal elements of the inverse QFIM account for the influence of the other unknown parameters on the estimation precision~\cite{Ragy:2016,Liu:2020}. Accordingly, we consider two types of estimation bounds. The first is obtained from the diagonal elements of the QFIM,
\begin{equation}
\Delta\lambda_i^{\rm diag}
=\frac{1}{\sqrt{F_{ii}^{Q}}},
\end{equation}
which characterizes the precision bound when the other parameters are treated as known. The second is obtained from the full inverse QFIM,
\begin{equation}
\Delta\lambda_i^{\rm full}
=\sqrt{\left[(F_Q)^{-1}\right]_{ii}},
\end{equation}
which incorporates the coupling between the parameters in the simultaneous estimation framework. Here, the bounds are expressed per probe, corresponding to \(N=1\); for \(N\) independent probes, they scale as \(1/\sqrt{N}\). It is worth noting that, in multiparameter quantum estimation, the symmetric-logarithmic-derivative QCRB is not necessarily jointly attainable for all parameters by a single measurement. Therefore, the QFIM-based bounds provide quantum precision benchmarks rather than automatically achievable simultaneous estimation precisions.

To investigate the information accessible through flavor detection, we further consider the classical Fisher information matrix (CFIM) associated with a measurement in the flavor basis. The three possible measurement outcomes correspond to the detection of electron, muon, and tau neutrinos, with probabilities
\begin{equation}
P_\alpha(\boldsymbol{\lambda})
=\left|\langle\nu_\alpha|\psi(\boldsymbol{\lambda})\rangle\right|^2,
\qquad \alpha=e,\mu,\tau.
\end{equation}
The CFIM for this measurement is defined as~\cite{Rao1992,Liu:2020}
\begin{equation}
F_{ij}^{C}
=
\sum_{\alpha=e,\mu,\tau}
\frac{1}{P_\alpha}
\frac{\partial P_\alpha}{\partial\lambda_i}
\frac{\partial P_\alpha}{\partial\lambda_j},
\end{equation}
where the sum is taken over outcomes with nonzero probabilities, with the appropriate limiting treatment adopted when a probability vanishes. The CFIM quantifies the information about the unknown parameters that can be extracted from flavor-resolved measurements. In contrast to the QFIM, which characterizes the information encoded in the quantum state, the CFIM depends on the chosen measurement scheme. Comparing their diagonal elements therefore allows us to examine how effectively flavor measurements access the quantum information associated with each parameter.

At a fixed baseline \(L\) and neutrino energy \(E\), the three flavor probabilities satisfy the normalization condition
\begin{equation}
P_e+P_\mu+P_\tau=1.
\end{equation}
Therefore, only two of the three probabilities are independent, and the CFIM constructed from these outcomes has a maximum rank of two, \(\operatorname{rank}(F^C)\leq 2\). Since we consider three unknown parameters, namely \(\delta_{\rm CP}\), the NSI magnitude, and the NSI phase, the CFIM cannot have full rank at a fixed baseline and energy. Consequently, the three parameters cannot all be independently estimated simultaneously using flavor measurements at a single energy and baseline. The corresponding three-parameter CFIM is singular, and its ordinary inverse does not exist. Thus, a standard multiparameter Cramér--Rao covariance bound based on the inverse of the full CFIM cannot be obtained in this setting. We therefore use the CFIM to examine the individual parameter sensitivities and the normalized coupling between parameter variations, rather than to derive a full three-parameter estimation bound. To verify the rank deficiency of the CFIM, we numerically evaluate its eigenvalues at representative neutrino energies. In both NSI scenarios, one eigenvalue vanishes at each selected energy, while the second nonzero eigenvalue is considerably smaller than the largest one at several energies. This confirms that the CFIM has rank at most two and indicates that the information available along its two independent sensitivity directions can be highly unequal.

In addition to the individual matrix elements, we investigate the normalized off-diagonal elements of the QFIM and CFIM, defined as
\begin{equation}
r_{ij}^{Q}
=\frac{F_{ij}^{Q}}
{\sqrt{F_{ii}^{Q}F_{jj}^{Q}}},
\qquad
r_{ij}^{C}
=\frac{F_{ij}^{C}}
{\sqrt{F_{ii}^{C}F_{jj}^{C}}},
\qquad i\neq j.
\end{equation}
These dimensionless quantities characterize the relative coupling between pairs of parameter variations within the respective information matrices. Their magnitudes indicate the degree of alignment between the corresponding parameter-sensitivity directions in the information description, while their signs distinguish positive and negative coupling. Values approaching \(+1\) or \(-1\) indicate strongly aligned or oppositely aligned sensitivity directions, respectively, whereas values close to zero indicate weak coupling. These normalized coefficients are used here as measures of information coupling and should not be interpreted as statistical correlations between estimated parameter values.

The combined analysis of the QFIM, CFIM, their normalized off-diagonal elements, and the QFIM-based estimation bounds provides a framework for examining the individual sensitivities, measurement accessibility, and multiparameter coupling associated with the NSI magnitudes, NSI phases, and the standard CP-violating phase in three-flavor neutrino oscillations.

\section{ RESULTS AND DISCUSSION}\label{4}

In this section, we begin by examining the QFI matrix to quantify the sensitivity of three-flavor neutrino oscillations to the presence of NSI. Our analysis focuses on two different off-diagonal NSI scenarios, characterized by nonzero $\epsilon_{e\mu}$ and $\epsilon_{e\tau}$ couplings, respectively, while the remaining off-diagonal coupling is set to zero in each case. We adopt a hybrid benchmark, in which the standard oscillation parameters are taken from the NuFIT 7.0 global analysis for normal mass ordering, while the benchmark values of the off-diagonal vector NSI couplings are taken from the corresponding phenomenological analyses of T2K and NO\(\nu\)A. These benchmark values are specified in Tables~\ref{tab:oscillation_parameters} and \ref{tab:nsi_parameters}. We consider neutrino propagation over a baseline of $L=1300~\mathrm{km}$, representative of the DUNE configuration, and investigate the energy dependence of the QFI matrix over $E=1-10~\mathrm{GeV}$. The present results should therefore be interpreted as state-level information benchmarks for a DUNE-like baseline, rather than realistic experimental sensitivities. All derivatives with respect to the CP-violating and NSI phases are evaluated in radians, although the corresponding benchmark values are quoted in degrees in Table~\ref{tab:oscillation_parameters}.

\begin{table}[htbp]
\centering
\caption{Best-fit values of the standard three-flavor neutrino
oscillation parameters for normal mass ordering, adopted from
the NuFIT 7.0 global analysis (ATM-tables variant)~\cite{NuFIT2026}.}
\label{tab:oscillation_parameters}
\begin{tabular}{lcc}
\hline\hline
Parameter & Best-fit value & Unit \\
\hline
$\theta_{12}$ & $33.45$ & degree \\
$\theta_{23}$ & $43.83$ & degree \\
$\theta_{13}$ & $8.60$  & degree \\
$\delta_{\rm CP}$ & $211$ & degree \\
$\Delta m^2_{21}$ & $7.449\times10^{-5}$ & $\mathrm{eV}^2$ \\
$\Delta m^2_{31}$ & $+2.506\times10^{-3}$ & $\mathrm{eV}^2$ \\
\hline\hline
\end{tabular}
\end{table}

\begin{table}[htbp]
\centering
\caption{Benchmark values of the off-diagonal NSI
parameters considered in this work~\cite{ChatterjeePalazzo2024}.}
\label{tab:nsi_parameters}
\begin{tabular}{lcc}
\hline\hline
NSI coupling & Magnitude & Phase \\
\hline
$\epsilon_{e\mu}$ & $0.125$ & $1.35\pi$ \\
$\epsilon_{e\tau}$ & $0.22$  & $1.70\pi$ \\
\hline\hline
\end{tabular}
\end{table}

\begin{figure*}[!htb]
    \centering
    \includegraphics[width=0.99\textwidth]{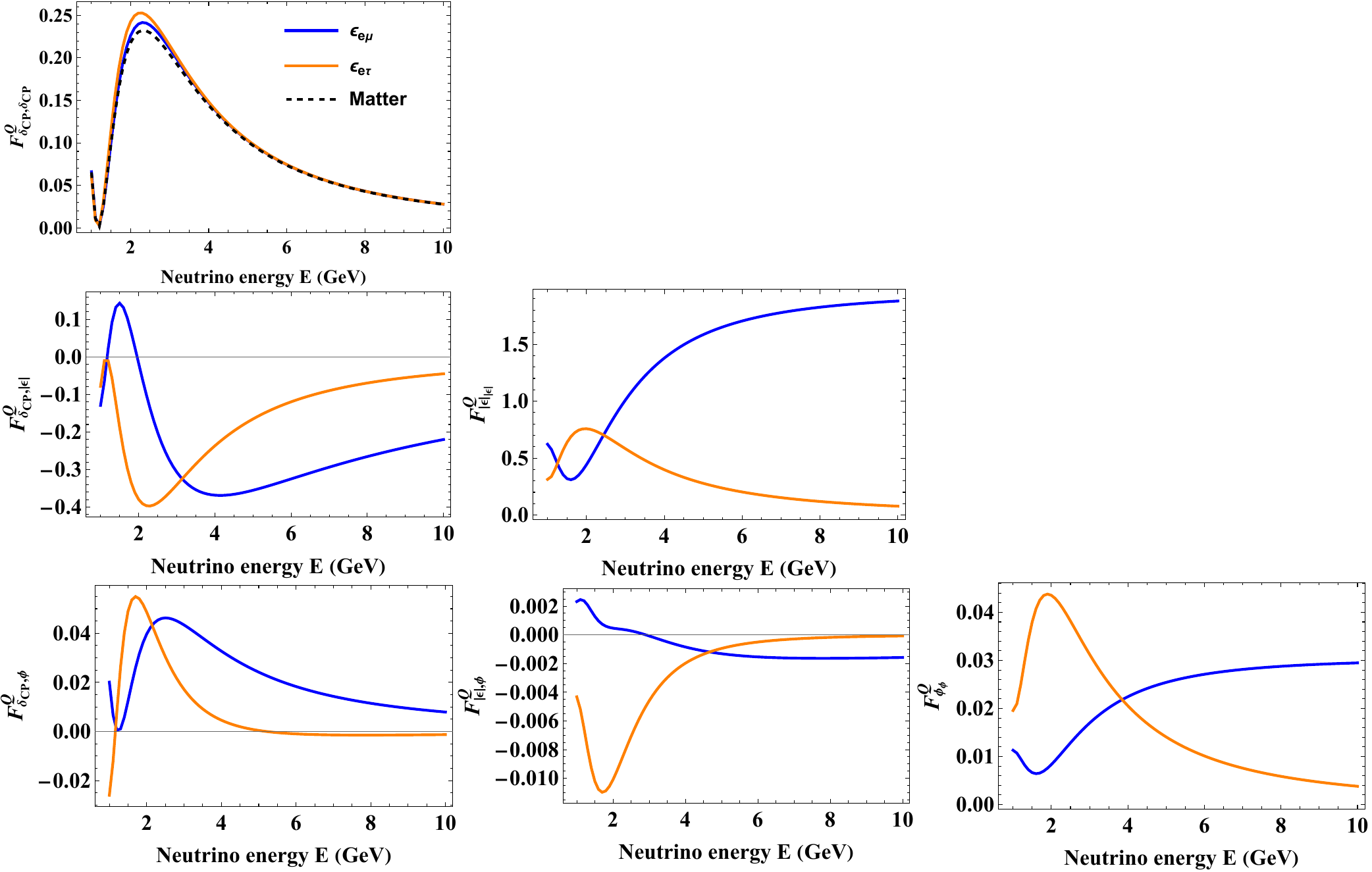}
   \caption{Energy dependence of the six independent QFIM elements for the $\epsilon_{e\mu}$ and $\epsilon_{e\tau}$ NSI scenarios at \(L=1300~\mathrm{km}\). Blue and orange curves correspond to the $\epsilon_{e\mu}$ and $\epsilon_{e\tau}$ NSI scenarios, respectively.
}
    \label{fig:1}
\end{figure*}

Figure~\ref{fig:1} illustrates the energy dependence of the six independent QFIM elements for the two NSI scenarios. Among the diagonal elements, the sensitivity to the standard CP-violating phase exhibits a pronounced maximum around \(E\simeq 2\)--\(2.5~\mathrm{GeV}\). The $\epsilon_{e\mu}$ and $\epsilon_{e\tau}$ curves exhibit very similar behaviour and lie slightly above the matter-only curve near the maximum, while all three curves converge at higher energies. This indicates that, at the adopted benchmark points, the two NSI channels produce comparable enhancements in the local quantum sensitivity to $\delta_{\rm CP}$, particularly around the sensitivity peak. In contrast, the diagonal elements associated with the NSI magnitude and phase exhibit more noticeable differences between the two scenarios. In particular, the energy dependence of \(F^Q_{|\epsilon_{\alpha\beta}||\epsilon_{\alpha\beta}|}\) differs substantially at higher energies, with the $\epsilon_{e\mu}$ contribution increasing while the $\epsilon_{e\tau}$ contribution decreases. The phase-related element, \(F^Q_{\phi_{\alpha\beta}\phi_{\alpha\beta}}\), also displays separate peak structures and energy-dependent behaviour for the two interaction channels. These differences indicate that the quantum sensitivity to NSI parameters depends strongly on the flavor structure of the interaction. The different energy dependences of the vacuum and matter terms help explain these trends. The vacuum contribution decreases as $1/E$, while the matter NSI contribution remains energy-independent. Thus, NSI sensitivity can persist at higher energies, whereas sensitivity to $\delta_{\rm CP}$ becomes less pronounced. The different behaviours of the $\epsilon_{e\mu}$ and $\epsilon_{e\tau}$ scenarios arise from their distinct effects on neutrino propagation and their interference with the standard oscillation amplitudes. The off-diagonal elements exhibit a more varied energy dependence, including changes in sign and magnitude across the considered energy interval. Such behaviour reflects the energy-dependent information coupling between the parameters. The different profiles of \(F^Q_{\delta_{\rm CP},\phi_{\alpha\beta}}\) in the two NSI scenarios highlight the different ways in which the standard CP phase and non-standard phases influence the propagated neutrino state. Overall, the results demonstrate that the quantum information structure is not uniform across the two NSI channels, even when the standard oscillation parameters and propagation conditions are kept identical. To examine the dependence on the CP-phase benchmark, we repeated the QFIM calculations using $\delta_{\rm CP}=1.44\pi$ for the $\epsilon_{e\mu}$ scenario and $\delta_{\rm CP}=1.42\pi$ for the $\epsilon_{e\tau}$ scenario, following Ref.~\cite{ChatterjeePalazzo2024}. The diagonal QFIM elements remain nearly unchanged, whereas the off-diagonal elements exhibit noticeable changes in their energy dependence. This indicates that individual parameter sensitivities are relatively stable, while the information-coupling structure is more sensitive to the choice of $\delta_{\rm CP}$.
\begin{figure*}[!htb]
    \centering
    \includegraphics[width=0.99\textwidth]{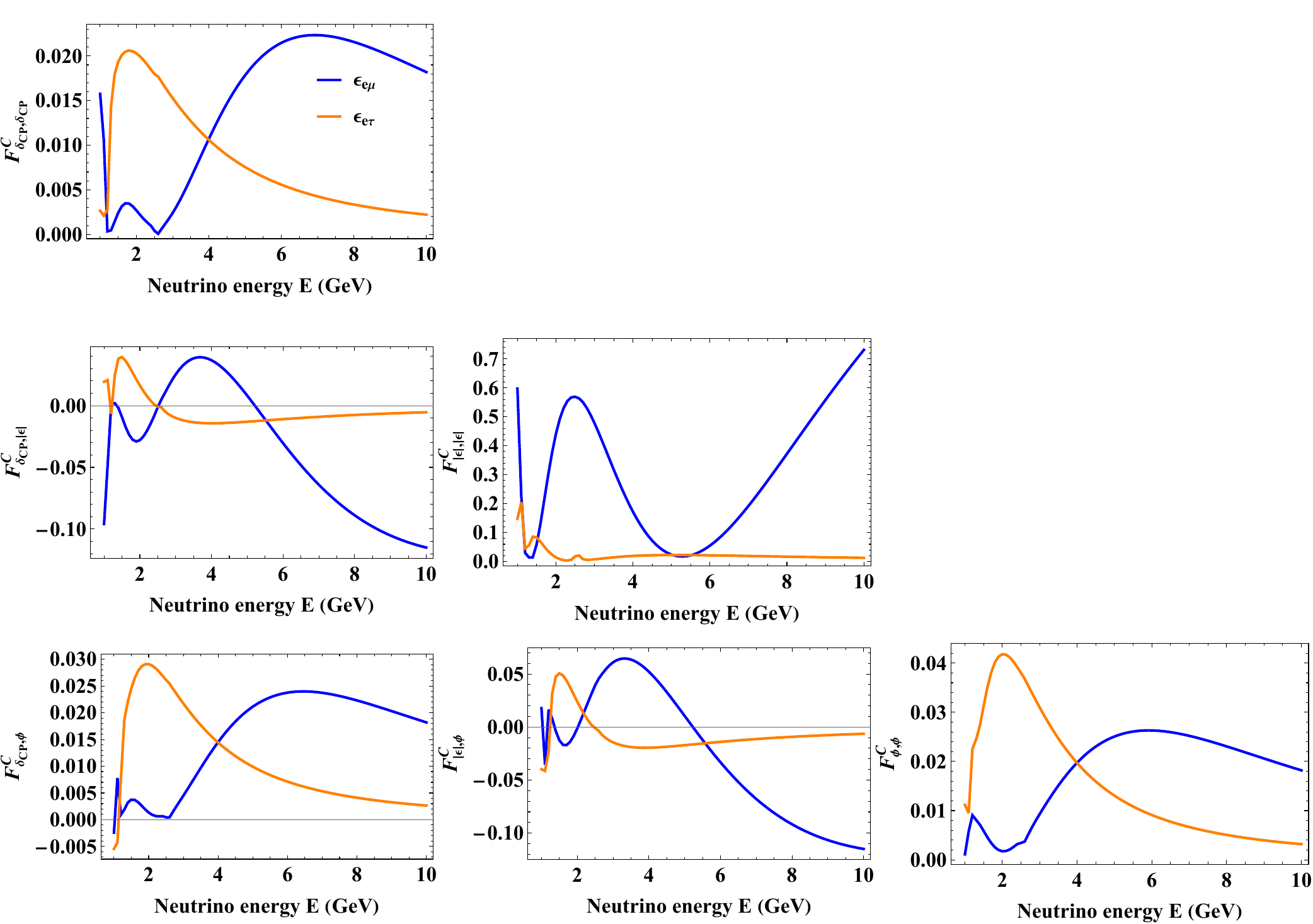}
   \caption{Energy dependence of the six independent elements of the CFIM for three-flavor neutrino oscillations with NSI at \(L=1300~\mathrm{km}\). Blue and orange curves correspond to the $\epsilon_{e\mu}$ and $\epsilon_{e\tau}$ NSI scenarios, respectively.
}
    \label{fig:2}
\end{figure*}

Figure~\ref{fig:2} presents the energy dependence of the six independent elements of the CFIM for the two NSI scenarios. The diagonal elements exhibit distinct energy-dependent behaviour, reflecting the sensitivity of flavor measurements to the individual parameters. For the CP-violating phase, \(F^C_{\delta_{\rm CP},\delta_{\rm CP}}\), the two scenarios display markedly different profiles, with the \(\epsilon_{e\mu}\) contribution developing a pronounced enhancement at higher energies, whereas the corresponding contribution from \(\epsilon_{e\tau}\) remains comparatively small over much of the energy range. A similar distinction is observed in the information associated with the NSI magnitude. The element \(F^C_{|\epsilon_{\alpha\beta}|,|\epsilon_{\alpha\beta}|}\) exhibits a pronounced energy-dependent structure for the \(\epsilon_{e\mu}\) scenario, while the corresponding response for \(\epsilon_{e\tau}\) is considerably smaller. The phase-related element, \(F^C_{\phi_{\alpha\beta},\phi_{\alpha\beta}}\), also shows a maximum at intermediate energies in each scenario, although the peak magnitudes and subsequent energy dependence differ. The off-diagonal parameter pairs exhibit more varied behaviour, with their magnitudes and signs changing across the energy range. These variations characterize the energy-dependent information coupling between the estimated parameters. In particular, the different profiles obtained for the two NSI scenarios indicate that the information accessible through flavor measurements depends on the flavor structure of the NSI interaction as well as on the neutrino energy.

\begin{figure*}[!htb]
    \centering
    \includegraphics[width=0.99\textwidth]{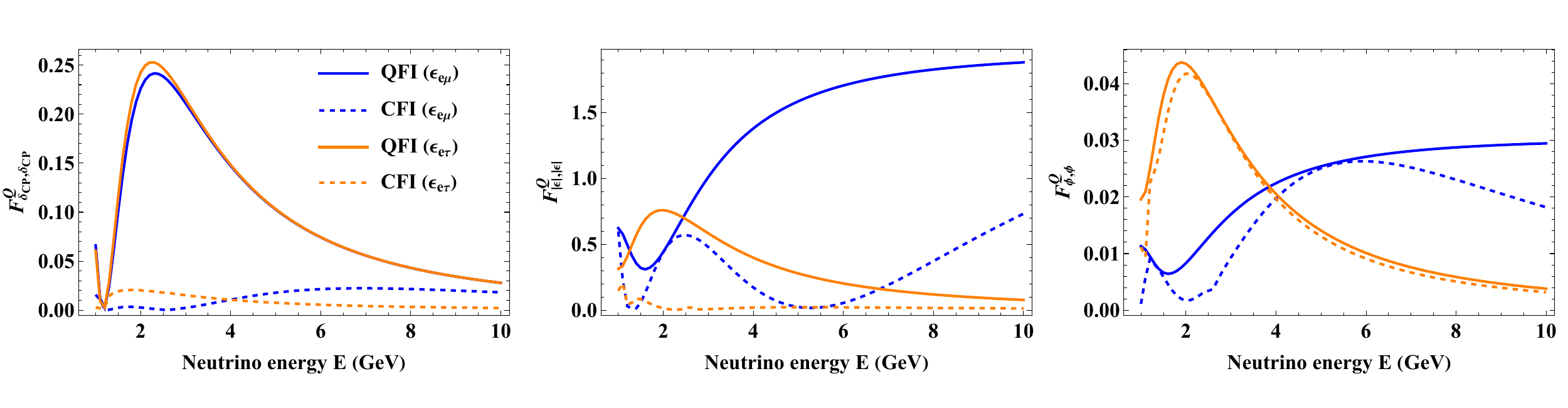}
   \caption{Comparison of the diagonal elements of the QFIM and CFIM as functions of neutrino energy for the $\epsilon_{e\mu}$ and $\epsilon_{e\tau}$ NSI scenarios at $L=1300~\mathrm{km}$. The three panels correspond to $\delta_{\rm CP}$, $|\epsilon_{\alpha\beta}|$, and $\phi_{\alpha\beta}$, respectively. Solid and dashed curves represent the QFIM and CFIM elements, respectively.
}
    \label{fig:3}
\end{figure*}

Figure~\ref{fig:3} compares the diagonal elements of the QFIM and CFIM as functions of neutrino energy for the two NSI scenarios. This comparison illustrates how the information encoded in the evolved neutrino state is reflected in the information accessible through flavor measurements. Although the CFIM elements remain below their corresponding QFIM elements, the difference between them varies considerably with the estimated parameter and neutrino energy. For the CP-violating phase \(\delta_{\rm CP}\) (left panel), both NSI scenarios exhibit a pronounced enhancement in the QFIM around \(E\simeq 2\)--\(3~\mathrm{GeV}\). The corresponding CFIM elements, however, remain considerably smaller throughout the energy range. This indicates that the flavor-measurement strategy adopted here accesses only a limited fraction of the quantum information available for estimating \(\delta_{\rm CP}\), particularly near the region of maximum quantum sensitivity. A different behaviour emerges for the NSI magnitude \(|\epsilon_{\alpha\beta}|\) (middle panel). In the \(\epsilon_{e\mu}\) scenario, the QFIM increases substantially towards higher energies, whereas the corresponding CFIM remains significantly smaller, even as it begins to increase at higher energies. For the \(\epsilon_{e\tau}\) scenario, the QFIM exhibits a maximum at relatively low energies, around \(1\)--\(2~\mathrm{GeV}\), followed by a gradual decrease. The CFIM displays a different energy dependence and approaches the corresponding QFIM more closely in parts of the lower-energy region. Thus, the accessibility of quantum information about the NSI magnitude depends strongly on the interaction channel and the energy considered.

\begin{table}[htbp]
\centering
\caption{Energy regions (in GeV) where the diagonal elements of the
CFIM and QFIM agree within a relative difference of 10\% for the
two NSI scenarios.}
\label{tab:qfim_cfim_agreement}
\begin{tabular}{lcc}
\hline
Parameter & $\epsilon_{e\mu}$ scenario & $\epsilon_{e\tau}$ scenario \\
\hline
$\delta_{\rm CP}$
& None
& $1.2$ \\

$|\epsilon_{\alpha\beta}|$
& $1.0,\;1.9$--$2.2$
& None \\

$\phi_{\alpha\beta}$
& $1.2$--$1.4,\;4.2$--$6.9$
& $1.2,\;1.8$--$6.0$ \\
\hline
\end{tabular}
\end{table}

For the NSI phase \(\phi_{\alpha\beta}\) (right panel), the correspondence between the QFIM and CFIM is more pronounced in certain energy regions. In particular, the two curves for \(\epsilon_{e\tau}\) exhibit close agreement around their intermediate-energy enhancement, approximately \(E\simeq 2\)--\(3~\mathrm{GeV}\). For \(\epsilon_{e\mu}\), the CFIM also approaches the QFIM in the higher-energy region, approximately \(E\simeq 5\)--\(8~\mathrm{GeV}\), although a difference remains. These features indicate that flavor measurements can access a substantial fraction of the quantum information about the NSI phase within particular energy intervals. Taken together, these results reveal a parameter-dependent and energy-dependent relationship between quantum and classical information. While the quantum information associated with \(\delta_{\rm CP}\) is not fully captured by flavor measurements over the considered energy range, substantially closer agreement can occur for the NSI magnitude and phase in selected energy regions. The \(\epsilon_{e\tau}\) scenario exhibits closer QFIM--CFIM agreement for phase estimation at intermediate energies, whereas the \(\epsilon_{e\mu}\) scenario retains a more pronounced difference for magnitude estimation at higher energies. To quantify the agreement between the QFIM and CFIM, we identify the energy points at which their corresponding diagonal elements differ by less than 10\% in relative terms. The relative difference is defined as
\begin{equation}
D_i(E)=\frac{|F^Q_{ii}(E)-F^C_{ii}(E)|}{F^Q_{ii}(E)}\times100\%.
\end{equation}
The energy range from 1 to 10 GeV is sampled in steps of 0.1 GeV. The results, summarized in Table~\ref{tab:qfim_cfim_agreement}, reveal a parameter-dependent and NSI-channel-dependent agreement. The reported energy intervals therefore correspond to the sampled points and should not be interpreted as exact continuous boundaries. For $\delta_{\rm CP}$, this criterion is satisfied only around $1.2\,\mathrm{GeV}$ in the $\epsilon_{e\tau}$ scenario, with no corresponding energy point identified for $\epsilon_{e\mu}$. For the NSI magnitude, agreement is found around $1.0\,\mathrm{GeV}$ and over $1.9$-$2.2\,\mathrm{GeV}$ in the $\epsilon_{e\mu}$ scenario, whereas no such region is identified for $\epsilon_{e\tau}$. In contrast, the NSI phase exhibits broader regions of agreement, extending over $1.2$-$1.4\,\mathrm{GeV}$ and $4.2$-$6.9\,\mathrm{GeV}$ for $\phi_{e\mu}$, and around $1.2\,\mathrm{GeV}$ and over $1.8$-$6.0\,\mathrm{GeV}$ for $\phi_{e\tau}$. These results highlight the dependence of the information accessible through flavor measurements on the estimated parameter and the NSI channel. 

\begin{figure*}[!htb]
    \centering
    \includegraphics[width=0.99\textwidth]{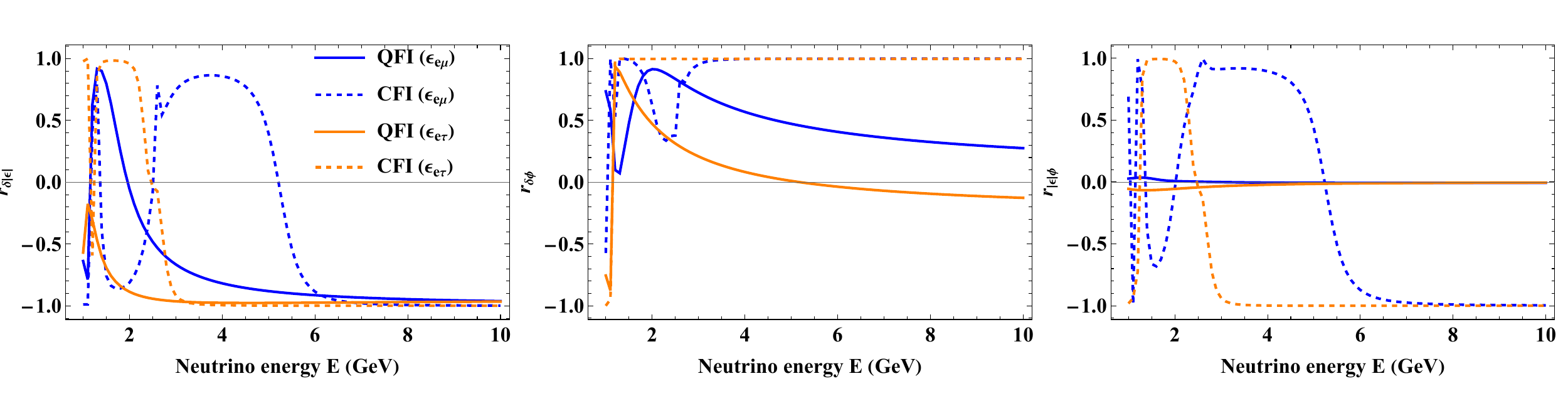}
   \caption{ Energy dependence of the normalized information-coupling coefficients for the three parameter pairs in the $\epsilon_{e\mu}$ and $\epsilon_{e\tau}$ NSI scenarios at $L=1300~\mathrm{km}$. Solid and dashed curves represent the QFIM and CFIM based coefficients, respectively.
}
    \label{fig:4}
\end{figure*}

Figure~\ref{fig:4} illustrates the energy dependence of the normalized information-coupling coefficients for the three parameter pairs. Unlike the diagonal Fisher information elements, these coefficients characterize the relative coupling between parameter-dependent directions in the corresponding information matrices. Their magnitudes and signs exhibit a pronounced dependence on neutrino energy and on the NSI interaction channel. For the pair \((\delta_{\rm CP},|\epsilon_{\alpha\beta}|)\) (left panel), both QFIM and CFIM based coefficients show substantial energy-dependent variations, including changes in sign. The extrema occur at different energies for the \(\epsilon_{e\mu}\) and \(\epsilon_{e\tau}\) scenarios, indicating that the information coupling between the standard CP phase and the NSI magnitude is sensitive to the flavor structure of the interaction. The middle panel shows the coupling between \(\delta_{\rm CP}\) and \(\phi_{\alpha\beta}\). The QFIM-based coefficients remain positive over the considered energy interval for the \(\epsilon_{e\mu}\) scenario, whereas the corresponding \(\epsilon_{e\tau}\) coefficient changes sign. In contrast, the CFIM-based coefficients exhibit pronounced variations and approach their limiting magnitudes at selected energies. This difference highlights the distinct coupling structures obtained from the quantum state and the adopted flavor measurement.

A particularly interesting feature appears in the right panel, which describes the coupling between the NSI magnitude and phase. The QFIM-based coefficients remain comparatively small throughout the energy range, with maximum absolute values of approximately $0.0355$ and $0.0662$ for the $\epsilon_{e\mu}$ and $\epsilon_{e\tau}$ scenarios, respectively. These maxima occur at $1.3 \mathrm{GeV}$ and $1.4 \mathrm{GeV}$, respectively. In contrast, the corresponding CFIM-based coefficients approach unity in magnitude at selected energies, indicating nearly aligned or oppositely aligned parameter-sensitivity directions in the flavor-measurement description. This behaviour suggests a possible loss of local parameter distinguishability. This behavior should be interpreted in light of the rank restriction of the CFIM, which has at most two independent directions for the three-parameter estimation problem at fixed baseline and energy. However, this rank restriction alone does not require every normalized coefficient to approach \(+1\) or \(-1\). The eigenvalue analysis further shows that the second nonzero eigenvalue can be much smaller than the largest one at selected energies, indicating additional near-degeneracy in the classical information matrix. Thus, the observed energy dependence reflects the interplay between neutrino oscillation dynamics, NSI effects, and the information limitations imposed by flavor measurements.

\begin{figure*}[!htb]
    \centering
    \includegraphics[width=0.99\textwidth]{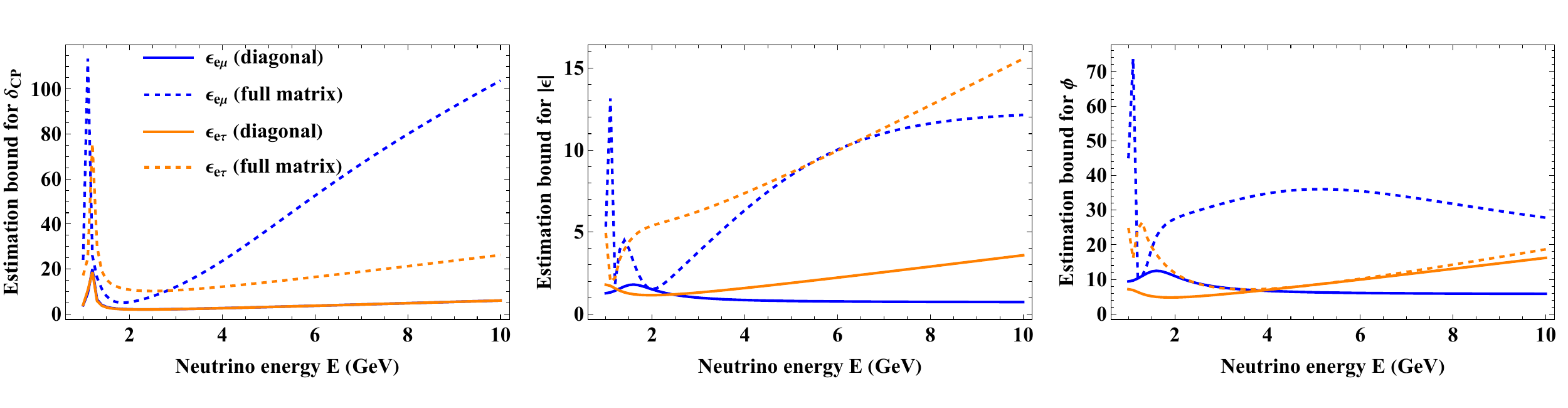}
   \caption{  Energy dependence of the diagonal-only and full-matrix QFIM-based estimation bounds for \(\delta_{\rm CP}\), \(|\epsilon_{\alpha\beta}|\), and \(\phi_{\alpha\beta}\) in the \(\epsilon_{e\mu}\) and \(\epsilon_{e\tau}\) scenarios at \(L=1300~\mathrm{km}\).
}
    \label{fig:5}
\end{figure*}

\begin{table}[htbp]
\centering
\caption{Minimum diagonal quantum Cramér--Rao bounds for the
estimated parameters in the $\epsilon_{e\mu}$ and
$\epsilon_{e\tau}$ scenarios, together with the corresponding
neutrino energies.}
\label{tab:diagonal_bounds}
\begin{tabular}{lccc}
\hline
NSI scenario & Parameter & Min. diagonal bound & Energy (GeV) \\
\hline
$\epsilon_{e\mu}$ & $\delta_{\rm CP}$ & 2.03 & 2.3 \\
$\epsilon_{e\mu}$ & $|\epsilon_{e\mu}|$ & 0.73 & 10.0 \\
$\epsilon_{e\mu}$ & $\phi_{e\mu}$ & 5.83 & 10.0 \\
\hline
$\epsilon_{e\tau}$ & $\delta_{\rm CP}$ & 1.99 & 2.3 \\
$\epsilon_{e\tau}$ & $|\epsilon_{e\tau}|$ & 1.15 & 2.0 \\
$\epsilon_{e\tau}$ & $\phi_{e\tau}$ & 4.78 & 1.9 \\
\hline
\end{tabular}
\end{table}

Figure~\ref{fig:5} presents the energy dependence of the QFIM-based estimation bounds for the three parameters, \(\delta_{\rm CP}\), \(|\epsilon_{\alpha\beta}|\), and \(\phi_{\alpha\beta}\), in the two NSI scenarios. The diagonal-only bounds describe the individual parameter-estimation precision, whereas the full-matrix bounds account for the coupling among all three parameters through the inverse QFIM. Their comparison therefore illustrates how multiparameter estimation can modify the precision inferred from individual QFIM elements. For the standard CP-violating phase \(\delta_{\rm CP}\) (left panel), the diagonal-only bounds remain comparatively small over most of the energy interval, whereas the full-matrix bounds exhibit a pronounced enhancement, particularly at low energies. The separation between the two bounds becomes increasingly evident towards higher energies. This indicates that accounting for the simultaneous estimation of the NSI magnitude and phase can substantially modify the precision associated with \(\delta_{\rm CP}\). A similar distinction is observed for the NSI magnitude \(|\epsilon_{\alpha\beta}|\) (middle panel). The diagonal-only bounds exhibit different energy dependences in the two scenarios. For \(\epsilon_{e\mu}\), the minimum occurs at the upper end of the investigated energy interval, whereas for \(\epsilon_{e\tau}\), it occurs at a considerably lower energy. The full-matrix bounds, in contrast, increase towards higher energies for both scenarios, illustrating the influence of parameter coupling on the precision of NSI magnitude estimation.

The right panel shows the bounds associated with the NSI phase \(\phi_{\alpha\beta}\). The diagonal-only bounds remain comparatively small, while the full-matrix bounds exhibit a stronger energy dependence. The two NSI scenarios also display different profiles, indicating that the effect of simultaneous parameter estimation on the phase precision depends on the flavor structure of the NSI interaction. The minimum diagonal estimation bounds for the three parameters
in each NSI scenario, along with the corresponding neutrino energies, are summarized in Table~\ref{tab:diagonal_bounds}. For \(\delta_{\rm CP}\), the minimum bounds are \(2.03\) and \(1.99\) rad for the \(\epsilon_{e\mu}\) and \(\epsilon_{e\tau}\) scenarios, respectively, both occurring at \(E=2.3~\mathrm{GeV}\). The corresponding minimum bounds for the NSI magnitudes are \(0.73\) for \(|\epsilon_{e\mu}|\) at \(10~\mathrm{GeV}\) and \(1.15\) for \(|\epsilon_{e\tau}|\) at \(2.0~\mathrm{GeV}\). For the NSI phases, the minimum bounds are \(5.83\) rad for \(\phi_{e\mu}\) at \(10~\mathrm{GeV}\) and \(4.78\) rad for \(\phi_{e\tau}\) at \(1.9~\mathrm{GeV}\). These results demonstrate that the energy regions providing the best individual estimation precision are parameter and NSI channel-dependent. Overall, the comparison between the diagonal-only and full-matrix bounds demonstrates the importance of accounting for parameter coupling in multiparameter quantum estimation. The individual diagonal elements alone do not provide a complete assessment of the estimation precision when the oscillation and NSI parameters are estimated simultaneously. Since the CP-violating and NSI phases are periodic, bounds exceeding \(2\pi\) indicate that useful phase precision cannot be obtained within the local estimation framework in those regions. To quantify the effect of parameter coupling on simultaneous estimation, we examine the ratio of the full-matrix estimation bound to the corresponding diagonal bound. This bound-inflation factor shows how much the formal precision benchmark increases when the three parameters are estimated simultaneously rather than individually. We find a particularly strong increase in the $\epsilon_{e\mu}$ scenario, where the maximum factors reach approximately 17.32, 16.65, and 7.63 for $\delta_{\rm CP}$, $|\epsilon_{e\mu}|$, and $\phi_{e\mu}$, respectively, at energies of 10.0, 10.0, and 1.1 GeV. In the \(\epsilon_{e\tau}\) scenario, the corresponding maximum factors are approximately 5.37, 4.83, and 4.57, occurring at 1.8, 2.5, and 1.3 GeV, respectively. This demonstrates that the precision inferred from individual parameter sensitivities can be substantially reduced by multiparameter coupling. The full-QFIM bounds provide formal local precision limits, which are not necessarily achievable simultaneously for all three parameters. 
\section{Conclusion}\label{5}

In this work, we have investigated multiparameter quantum estimation in three-flavor neutrino oscillations in matter with NSI, considering the \(\epsilon_{e\mu}\) and \(\epsilon_{e\tau}\) scenarios separately. We have studied the energy dependence of the QFIM and CFIM for \((\delta_{\rm CP},|\epsilon_{\alpha\beta}|,\phi_{\alpha\beta})\), their information-coupling structure, and the corresponding quantum estimation bounds. The diagonal QFIM elements reveal distinct energy-dependent sensitivity patterns for the two NSI scenarios. The information about \(\delta_{\rm CP}\) exhibits a pronounced maximum around \(2\)–\(3~\mathrm{GeV}\) in both scenarios. Compared with standard matter effects alone, NSI enhance the CP-phase QFI near this maximum, while their impact becomes negligible at higher energies. In contrast, the information about \(|\epsilon_{e\mu}|\) and \(\phi_{e\mu}\) increases towards \(10~\mathrm{GeV}\), whereas that about \(|\epsilon_{e\tau}|\) and \(\phi_{e\tau}\) is enhanced around \(2~\mathrm{GeV}\). The off-diagonal elements further reveal parameter coupling, with relatively weak normalized magnitude-phase coupling in the QFIM, reaching maximum absolute values of approximately \(0.03547\) and \(0.066\) in the two scenarios, respectively.

The comparison between QFIM and CFIM shows that the accessibility of quantum information through flavor measurements depends on both the parameter and the NSI channel. A substantial difference is observed for \(\delta_{\rm CP}\), whereas closer agreement occurs for the NSI phases in specific energy regions: around \(2\)–\(3~\mathrm{GeV}\) for \(\phi_{e\tau}\) and approximately \(5\)–\(8~\mathrm{GeV}\) for \(\phi_{e\mu}\). Moreover, the normalized CFIM coefficients approach unity in magnitude at selected energies, indicating nearly aligned sensitivity directions and a possible loss of local distinguishability between the NSI magnitude and phase. This behavior is consistent with the rank deficiency of the CFIM for three-parameter estimation at a fixed energy and baseline. Finally, the estimation bounds demonstrate that parameter coupling can significantly affect simultaneous estimation. The full-matrix bounds can be considerably larger than the corresponding diagonal bounds, showing that individual parameter sensitivities alone do not determine multiparameter precision. The minimum diagonal estimation bounds for the NSI magnitudes also occur at different energies in the two scenarios: $0.73$ for $|\epsilon_{e\mu}|$ at $10\,\mathrm{GeV}$ and $1.15$ for $|\epsilon_{e\tau}|$ at $2\,\mathrm{GeV}$. Overall, our results establish the importance of considering quantum information, measurement accessibility, and parameter coupling together when investigating NSI in neutrino oscillations. An extension to realistic event-level analyses, including detector effects and systematic uncertainties, remains an important direction for future work.

\section*{Acknowledgements}
This work was supported by the National Natural Science Foundation of China under Grant No. T2241005, as well as the start-up fund of USTC.

\bibliography{refer1}

\end{document}